\documentclass{article}
\usepackage{iclr2026_conference,times}

\usepackage{amsmath,amsfonts,bm}

\def\eqref#1{equation~\ref{#1}}

\def\1{\bm{1}}

\DeclareMathAlphabet{\mathsfit}{\encodingdefault}{\sfdefault}{m}{sl}
\SetMathAlphabet{\mathsfit}{bold}{\encodingdefault}{\sfdefault}{bx}{n}

\usepackage[utf8]{inputenc}
\usepackage[T1]{fontenc}
\usepackage{hyperref}
\usepackage{url}
\usepackage{booktabs}
\usepackage{amsfonts}
\usepackage{nicefrac}
\usepackage{microtype}
\usepackage{xcolor}
\usepackage{threeparttable}
\usepackage{longtable}
\usepackage{colortbl}
\usepackage{xurl}
\usepackage{tabularx}
\usepackage{graphicx}

\usepackage{multirow}
\usepackage{enumitem}
\usepackage{array}

\definecolor{taskfill}{RGB}{237,241,246}
\newcounter{researchtask}
\makeatletter
\newcommand{\researchtask}[1]{%
  \par\medskip\refstepcounter{researchtask}%
  \noindent\colorbox{taskfill}{%
    \parbox{\dimexpr\linewidth-2\fboxsep\relax}{%
      \textbf{Research Task \theresearchtask}\quad #1}}%
  \par\nobreak\vspace{0.4\baselineskip}\nobreak
  \@afterindentfalse\@afterheading}
\makeatother

\iclrfinalcopy

\AtBeginDocument{\fancyhead{}}
\begin{document}

\title{AI Agents Are Not \emph{Agents}: A Research Agenda for Fiduciary Duties and Accountability in AI Delegation}

\author{
Inyoung Cheong\textsuperscript{1,2} \quad
Wenyue Hua\textsuperscript{3} \quad
Julie Zhang\textsuperscript{4} \quad
Robert Mahari\textsuperscript{5} \\
\textbf{Tobin South\textsuperscript{6}} \quad
\textbf{Zexue He\textsuperscript{6}} \quad
\textbf{Alex Pentland\textsuperscript{6,7}} \quad
\textbf{Jiaxin Pei\textsuperscript{8}}\thanks{Correspondence to icheong@law.harvard.edu, wh2677@columbia.edu and jiaxinpei@utexas.edu} \\
\textsuperscript{1}University of Washington \quad
\textsuperscript{2}Harvard Berkman Klein Center \quad
\textsuperscript{3}Columbia University \\
\textsuperscript{4}Stanford University \quad
\textsuperscript{5}Stanford Center for Legal Informatics \\
\textsuperscript{6}Stanford Institute for Human-Centered AI \quad
\textsuperscript{7}MIT Media Lab \quad
\textsuperscript{8}The University of Texas at Austin
}

\maketitle

\begin{abstract}
From lawyers to real estate brokers, delegation from principals to agents is ubiquitous in human society.
Fiduciary principles have long governed entrusted discretion
in human relationships, protecting those vulnerable to
their agents' abuse.
Earlier proposals in legal scholarship drew on these
principles to constrain digital platform providers' exploitation
of personal data.
AI agents' discretion in carrying out delegated tasks
invites a more direct comparison with human agents.
Our thematic review of 62 academic, policy, and practitioner
sources traces a \emph{fiduciary turn} in which expectations
of loyalty increasingly focus on the AI agent itself,
viewed as distinct from its provider, often with the user
positioned as its principal.
However, this seemingly intuitive relationship can obscure continuing
provider control and the allocation of legal responsibilities. Without close scrutiny of the structural differences between
human and AI agency, proposals intended to align agents
with users' interests risk assigning users responsibilities
beyond their control while imposing ill-defined or even hollow mandates on AI agents.
Drawing on common-law agency principles and research trajectory
on AI capabilities and limitations, we develop a research
agenda to connect fiduciary protection with the practical
capacities of those directing and operating AI agents.
We call for studies of when reliance warrants protection,
how delegated authority relates to retained control,
and how evaluations of agent trajectories and safeguards
can inform standards of conduct.
These investigations require legal and technical researchers
to refine one another's assumptions and methods, so that
legal principles inform system design and evidence about
system behavior, in turn, informs duties and responsibility.
\end{abstract}

\setcounter{footnote}{0}

\section{Introduction}\label{sec:intro}

\begin{figure}
    \centering
    \includegraphics[
        width=0.8\linewidth,
        trim={0 40mm 0 0},
        clip
    ]{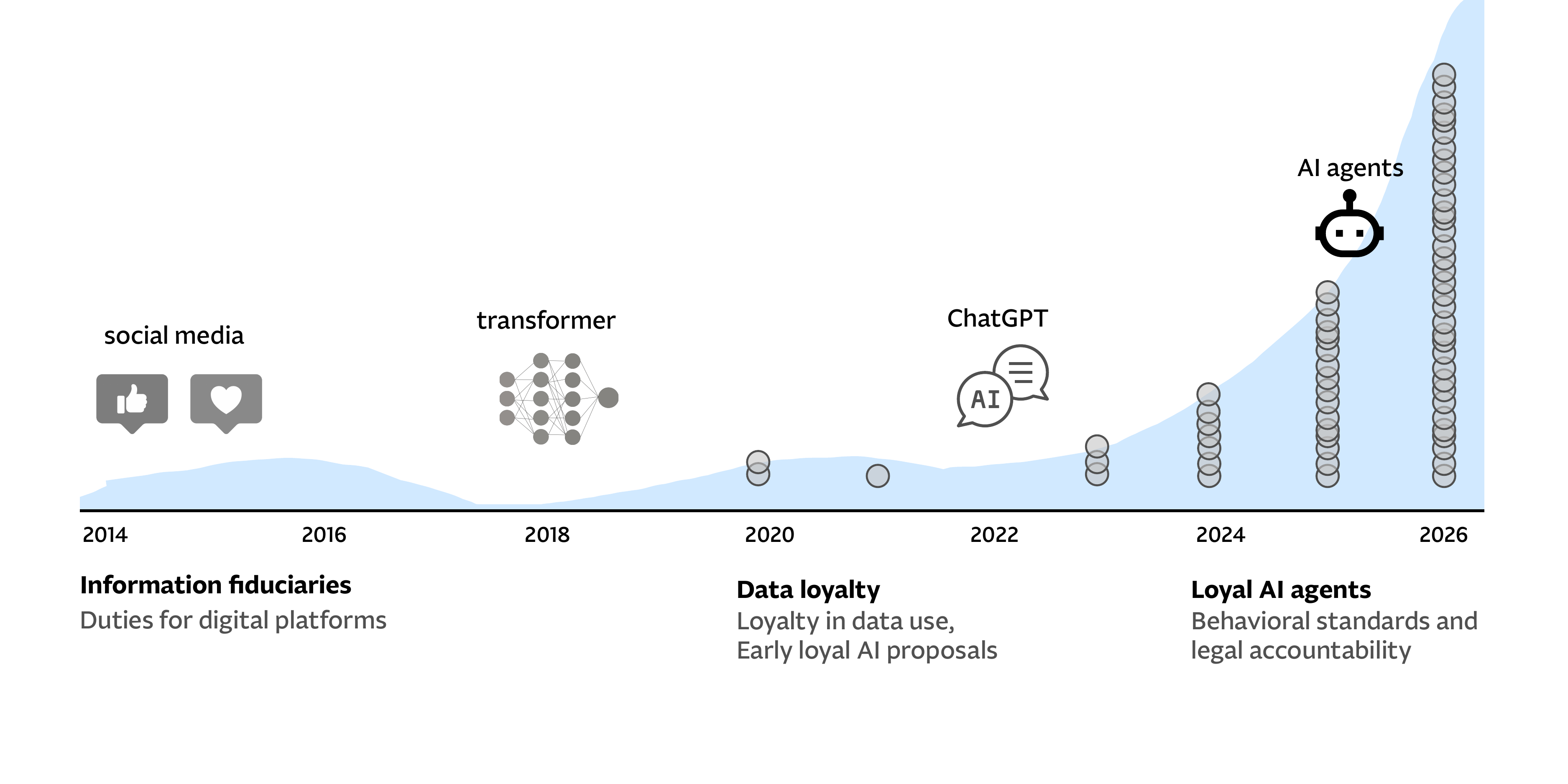}
    \caption{\textbf{The trajectory of fiduciary thinking in digital
    technologies.} The figure illustrates three phases in the evolution of fiduciary thinking in digital technologies: from information fiduciaries, through data loyalty following a period of relative lull, to a sharp expansion of fiduciary thinking around loyal AI agents. Section~\ref{sec:corpus-results} examines in greater detail the various forms of fiduciary thinking concerning AI agents that have emerged since 2020.}
    \label{fig:fiduciary-trajectory}
\end{figure}

Consider asking an AI agent to book a family trip. The agent must choose among flights, hotels, and booking conditions, contact service providers, and decide when to seek further instructions. A completed booking may still leave the user poorly served if the agent favors an affiliated hotel, overlooks a cancellation restriction, or discloses information that the transaction did not require. As agents\footnote{We use \textit{AI agent} to refer to a system that accepts a goal and selects and invokes external tools, typically through a language model integrated with tools, memory, and a planning loop.} become ever more capable, users are being invited to delegate choices whose consequences extend beyond an individual response. Evaluations already document overspending and unfavorable deals in simulated consumer markets, as well as disclosures of private information in agent negotiations \citep{zhu2025automated,liu2026sovereign,li2026whose, chaosofagents}

Fiduciary duties--from the Latin \emph{fiducia}, meaning ``trust'' or ``confidence''--in common law offer longstanding principles for these concerns. For example, agency law in the United States outlines human agents' duties of loyalty, care, and obedience to lawful instructions owed to their principals \citep{restatementAgency2006,demott2019fiduciary}. Legal scholars have tinkered with applying fiduciary duties to digital services for data protection~\citep{balkin2015information,richards2021duty}. As described in Section~\ref{sec:fiduciary-transition}, AI agents supercharge these ideas because their services indeed resemble what human agents do. Compared to social media and search engines, AI agents involve a clear \emph{delegation} from the user. To achieve user-specified goals, they are authorized to take intermediate steps depending on environmental variables. Due to this intellectual fit, not only legal scholars but also computer scientists discuss how to bind and evaluate AI agents, guided by fiduciary principles~\citep{aguirre2020loyalty,benthall2023designing,desai2026taming,liu2026sovereign,zhang2026authorization,lee2027shadow}.

We call this development the \textbf{fiduciary turn}:
treating the \emph{AI agent}, distinct from its provider, as a bearer of fiduciary obligations,
often positioning the user as its principal.
Figure~\ref{fig:fiduciary-trajectory} situates this turn within
a longer trajectory of fiduciary thinking in digital governance,
which has gained renewed prominence with the rise of AI agents.
Our analysis does not presuppose legal personhood for AI agents.
Instead, we highlight a growing tendency to direct duties
toward the AI agent for safety purposes, treating it
as somewhat distinct from its providers.\footnote{We follow the terminology in the EU AI Act.
A \textit{provider} develops or commissions an AI system
or general-purpose AI model or puts the
system into service.
We distinguish \textit{model providers}, which supply
general-purpose AI models, from \textit{system providers},
which supply AI systems incorporating such models.
The latter correspond to the Act's \textit{downstream
providers}, whether they integrate their own models
or those supplied by others.
A \textit{deployer} uses an AI system under its authority,
excluding use for personal, non-professional activities
\citep[Arts.~3(3), 3(4), 3(68)]{EUAIAct2024}.
We therefore refer to a consumer delegating a personal task as a \textit{user}, rather than a deployer.
Where the distinction is unnecessary, \textit{provider}
covers both model and system providers.}
Our thematic review of 62 publications traces this tendency
across disciplines, while revealing substantial variation
and unresolved questions (Section~\ref{sec:fiduciary-mapping}). These include which relationships warrant fiduciary
protection, which actors occupy the agent and principal
roles, and who should bear responsibility when harm occurs.

We argue that translating fiduciary principles into effective
and fair safety standards and legal protections requires
substantial development in both technology and legal theories. This work must account
for differences in the motivations and operation of human and
AI agents. Human agents have motivations of their own, while
AI agents' behavior is steered by design choices, instructions,
and controls distributed across multiple actors. Positioning
the user as a ``principal'' also raises the possibility of legal
responsibility beyond that ordinarily associated with being
a consumer. We identify \textbf{four connected challenges}: (1) defining
the scope of protected relationships, (2) allocating
responsibility under distributed control, (3) specifying
behavioral standards, and (4) securing evidence and recourse. To address these challenges,
we propose \textbf{seven joint research tasks} in Section~\ref{sec:research-agenda} to translate
legal principles into design requirements and use empirical
evidence to refine legal duties and the allocation of
responsibility. This research agenda identifies opportunities
for cross-disciplinary collaboration to keep AI agents'
growing delegated power in check, contributing to the FAccT
community's growing work on AI-agent safety and accountability
\citep{chan2023harms,manzini2024should,chan2024visibility,staufer20262025}.

\section{Background: Agency Law, Delegation, and Responsibility}
\label{sec:legal-background}

This section explains how agency law governs delegated
action: agents owe duties to the principals they represent,
while principals receive protection but may also bear
legal responsibility for agents' dealings with third parties.

\subsection{Agency Is a Form of Fiduciary Relationship}\label{sec:legal-personhood}
The word \emph{agent} is used broadly in everyday language and as a technical term in computer science. Agency law gives it a more specific meaning, developed long before the rise of AI agents, to govern relationships in which one person acts on another's behalf, such as a real estate broker representing a buyer. In the United States, agency law has developed largely through state common law. We primarily draw on the \emph{Restatement (Third) of Agency} \citep{restatementAgency2006} (hereinafter, Restatement), which synthesizes this body of law and provides influential, though nonbinding, guidance to courts. Agency is one category within the broader law of \emph{fiduciary relationships}. Agents owe fiduciary duties to their principals, but fiduciary obligations also arise in other relationships, including those involving trustees, corporate directors, and professional advisers. The content and enforcement of these duties vary with the relationship and the applicable law. We focus on agency law because it provides a general framework for delegated representation across professions.

Notably, the Restatement reserves the roles of principal and agent for legal persons, expressly excluding computer programs (\S~1.04(5) cmt.~e). Although we review proposals concerning legal personhood
in Section~\ref{sec:fiduciary-mapping}, we bracket that
status question for purposes of our analysis. We examine the \emph{conceptual fit} between AI-mediated delegation and legal agency by adopting a \emph{functional assumption}. We provisionally treat a system as occupying the agent's role when it pursues a delegating party's goals, exercises discretion over how to achieve them, and acts on that party's behalf subject to its ongoing direction. This assumption allows us to examine the fit and limits of agency principles without resolving whether software can possess legal personhood.

\subsection{Principal Status Carries Protection and Legal Exposure}
Agency law and other fiduciary laws distinguish \emph{inward-looking} and \emph{outward-looking} dimensions~\citep{lee2027shadow}. Inward-looking rules govern the relationship \emph{between principal and agent}, imposing duties that protect the principal against misuse of delegated authority. Outward-looking rules govern the consequences of the agent's interactions with \emph{third parties}, including when those interactions bind the principal or expose them to liability.

\textbf{Inward-Looking Duties Protect Principals Who Entrust Discretion.}
Delegation allows a principal to draw on an agent's expertise, time, and judgment, but also creates vulnerability. An agent acting beyond the principal's immediate observation may favor its own interests or perform carelessly. Agency law addresses these risks through duties that constrain the agent's conduct and support the principal's ability to monitor and direct the work \citep{demott2019fiduciary}.

The \emph{duty of loyalty} lies at the heart of agency law. It addresses the risk that an agent will use entrusted authority to advance its own or another party's interests at the principal's expense. The duty requires the agent to act loyally for the principal's benefit in matters connected with the agency relationship, restricting material benefits obtained from third parties through the agent's position, adverse dealings, competition with the principal, and misuse of the principal's property or information (\S\S~8.01--8.05). Loyalty alone, however, does not ensure competent performance. The agent must also exercise the \emph{care and diligence normally expected in comparable circumstances}, taking account of special skills claimed (\S~8.08). It must act within its actual authority and \emph{comply with the principal's lawful instructions} (\S~8.09). To enable the principal to monitor and direct the work, the agent must also make reasonable efforts to provide information it knows or has reason to know the principal would wish to have, or that is material to its duties (\S~8.11).

\textbf{Outward-Looking Rules Protect Third Parties and Can Expose Principals to Liability.}
A breach of these internal duties does not necessarily release the principal from obligations to a third party. Agency law separately determines when an agent's dealings have legal consequences for the principal. One basis is \emph{actual authority}: the agent reasonably understands the principal's words or conduct as permission to act. Another is \emph{apparent authority}: the principal's words or conduct lead a third party reasonably to believe that the agent is authorized, even when actual authority is absent (\S\S~2.01, 2.03). When an agent contracts with either form of authority for a \emph{disclosed principal}---one whose existence and identity are known to the third party---the principal is bound by the contract that the agent made (\S~6.01).

Beyond contractual liability, agency law may hold principals legally accountable for their agents' conduct. A principal may be directly liable for an agent's
tortious conduct undertaken with actual authority
or ratified by the principal
(\S\S~7.03(1)(a), 7.04). Under the doctrine of \emph{respondeat superior} (Latin for ``let the master answer''), an employer may also be vicariously liable for an employee's tort committed \emph{within the scope of employment}, even when the employer did not authorize the particular wrongful act (\S~7.07). This rule applies to employment relationships, not every agency relationship. Perhaps more strikingly,
agency law may attribute to the principal even knowledge
that the principal does not actually possess. For purposes
of the principal's legal relations with third parties,
notice of facts known or reasonably knowable to the agent
is imputed to the principal when those facts are material
to the agent's duties, subject to exceptions (\S~5.03).
Principal status thus entails not only legal protections through inward-looking governance
but also substantial legal exposure through outward-looking governance
\citep{demott2026agentic}.%

The inward- and outward-looking governance are closely connected. By protecting third parties, outward-looking rules can expose principals to consequences of conduct that conflicts with their interests or intentions. Inward-looking duties address that vulnerability by constraining the agent and providing a basis for recourse \citep{lee2027shadow}. Applying agency law thus requires attention to both levels of governance.

\section{Why AI Agents Invite Fiduciary Doctrine}
\label{sec:fiduciary-transition}

This section traces fiduciary thinking from digital
platforms to AI agents, whose delegated authority and
autonomy inspire proposals to impose duties on the
machine itself to protect users vulnerable to its decisions
and actions.

\subsection{Information Fiduciary Proposals and Their Critics}
The broader fiduciary tradition of protecting those who entrust others with power over their interests has inspired proposals to constrain the power of digital services. Prominently, Balkin argued in the mid 2010s that online platforms should be treated as \emph{information fiduciaries} in the context of data protection. Online platforms, such as search engines and social media, learn a great deal about users' personal data and preferences, and use such valuable information for their profits. But users have little ability to monitor how that information is collected, analyzed, used, and sold. This information asymmetry creates a power imbalance, which creating opportunities for exploitation such as targeted advertising and Balkin noted, duties of care, loyalty, and confidentiality could constrain data exploitation practices, such as political manipulation and deceptive design \citep{balkin2015information}. To materialize this idea, Balkin and Zittrain further proposed a ``grand bargain'': in exchange for agreeing to protect users' personal data and refrain from exploiting their trust, online service providers would gain protection from legal liability under a uniform set of federal rules \citep{balkin2016grandbargain}. Grimmelmann developed a related argument for understanding search engines as ``advisers'' whose responsibilities arise from users' reliance on their recommendations \citep{grimmelmann2014speech}. Richards and Hartzog developed the extensive scholarship on the idea of ``data loyalty'', moving from its theoretical foundations to concrete legislative proposals for preventing self-dealing and exploitation by digital service providers \citep{richards2021duty, richards2023concrete}.

However, despite considerable scholarly attention, these
proposals gained little legislative traction. Several scholars
questioned the fit between traditional fiduciary
relationships and the institutional structure of digital
platforms. Unlike traditional fiduciaries serving particular
clients, platforms serve millions of users whose interests
may conflict with one another, while operating as corporations
accountable to their shareholders. Notably, Khan and Pozen questioned whether fiduciary duties could constrain platforms' surveillance-based business models and structural power, and whether the analogy would displace more substantial public regulation \citep{khan2019skeptical}. Cohen questioned whether familiar fiduciary relationships could be reproduced at the speed and scale of platforms. As Cohen put it, ``Classic fiduciaries---doctors, lawyers, priests---operated on small scales and at human rhythms for a reason'' \citep{cohen}. Haupt defended the value of fiduciary analogies while cautioning against reliance on professional relationships (e.g., doctors, lawyers), suggesting trustees as another model \citep{haupt2020platforms}. In a later reassessment, Marks locates the difficulty in platforms' lack of a defined purpose, meaningful delegation, and trust-based vulnerability \citep{marks2026fiduciary}. On his account, information asymmetry alone does not supply the relationship on which fiduciary protection depends.

\subsection{Are Fiduciary Principles a Better Fit for AI Agents?}

\begin{figure}
    \centering
    \includegraphics[
        width=\linewidth,
        trim={0 40mm 0 0},
        clip
    ]{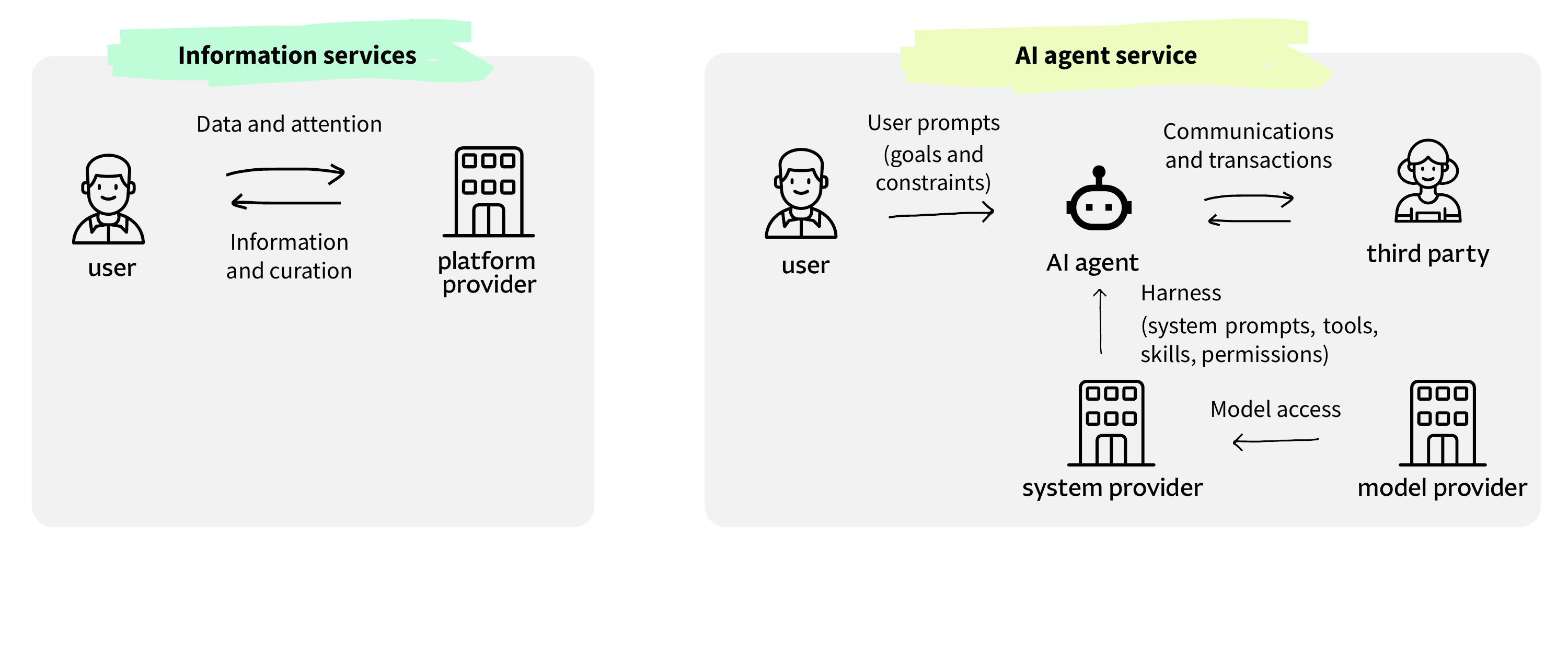}
    \caption{\textbf{A comparison of information services (e.g., social media and search engines) and user-directed AI agent services}. In information services, users exchange data and attention for information and curation. In AI agent services, users specify goals and constraints, and agents act on their behalf toward third parties. These actions remain shaped by the system provider's configurations and permissions and the model provider's underlying model.}
    \label{fig:comparison}
\end{figure}

AI agents give the \emph{relational focus} of fiduciary principles new force. As Figure~\ref{fig:comparison} illustrates, users can delegate tasks to systems that act on their behalf toward third parties. The four features make the analytical fit particularly salient.

\vspace{0.1cm}
\textbf{Action Toward Third Parties.}
AI agents equipped with the relevant tools can place orders, negotiate bills, and submit complaints, combining natural-language communication with structured exchanges through APIs. They can issue confirmations, place holds, and make representations \emph{on a user's behalf}. A seller or service provider may rely on those communications, so the consequences extend beyond the user giving instructions. \citet{zhu2025automated} model negotiations and transactions between consumer and merchant agents, finding that some agents overspend or accept unreasonable deals. These interactions raise questions familiar to agency law: what authority has been granted, which commitments bind the represented party, and when a third party's reliance deserves protection.

\vspace{0.1cm}
\textbf{User-Defined Purposes and Constraints.}
In user-directed delegation, the user's task gives these actions a purpose and supplies criteria for evaluating the system's choices. A user can ask an agent to ``reschedule my afternoon meetings around a 3~p.m.\ daycare event,'' adding constraints such as ``don't cancel with client X'' or ``use my company account.'' With the necessary permissions, the agent can inspect the calendar, propose alternatives, contact attendees, and revise its plan when someone declines. Architectures combining language models, task planning, and tool execution provide mechanisms for this division of labor \citep{shen2023hugginggpt,mavroudis2024langchain}. Alongside preferences inferred from browsing behavior and likes, users can now state objectives and constraints intended to govern the system's actions. Whether agents follow these instructions across a task has become an active area of research \citep{qi2025agentif,xie2024travelplanner}. The user's instructions do not determine every aspect of system behavior, but they provide a basis for assessing whether the agent serves the given purpose.

\vspace{0.1cm}
\textbf{Discretion over Execution.}
Users may specify goals and constraints while leaving an AI agent to choose intermediate steps and revise its plan as circumstances change. REALM-Bench, for example, evaluates planning and scheduling under unexpected disruptions that require agents to adapt their plans \citep{geng2026realm}. How much decision-making remains with the user is itself a design choice. \citet{feng2025levels} distinguish levels of autonomy according to whether users act as operators, collaborators, consultants, approvers, or observers. This allocation of judgment invites comparison with human agents, who can exercise discretion while remaining subject to a principal's direction. DeMott explains that fiduciary duties guide agents' interpretation of instructions, while duties of obedience and information provision support the principal's continuing control \citep{demott2019fiduciary}. For AI agents, the analogy suggests evaluating whether adaptations serve the entrusted purpose, remain within authorized scope, and warrant further direction from the user.

\vspace{0.1cm}
\textbf{Behavioral Requirements Addressed to the Model.}
For social media services, platform policies such as Meta's
Community Standards \citep{metaCommunityStandards} explain
the company's content rules to the public. They describe
what ``the company'' will enforce, rather than what its
``algorithms'' must do. System prompts, in contrast, comprise \emph{duty statements} for systems (``Do not blatantly endorse political groups or parties \ldots'') \citep{lin2026aispausercentricpromptauditing}. Anthropic's Constitution addresses Claude, articulating expectations about its values and judgment \citep{anthropic2026constitution}. Developers place these duties, expecting the instructions to anchor models' conduct as their strategies adapt to changing circumstances. As with fiduciary duties, general standards are expected to guide judgment as specifying every appropriate action is in advance impractical. This form of address treats the model as a recipient of normative guidance expected to exercise judgment in applying it. It resembles legal directives addressed to human actors, making the extension of fiduciary principles to AI agents seem natural.

\vspace{0.2cm}

These four features make an AI agent appear somewhat separate from its provider. In the social media context, criticism commonly focused on the company, with its algorithms understood as parts of the service. With AI agents, we can speak of a ``rogue AI agent'' without necessarily describing its provider as rogue. A user can ``hire'' an agent to manage an email inbox or travel itinerary, establishing what appears to be a direct relationship with a representative. This perceived separation explains a central move in the \textbf{fiduciary turn}: \textbf{treating the \emph{machine} in which the machine itself is treated as a bearer of fiduciary obligations, often with the user as the principal.}. The following section examines how this notion emerges in academia and policy discussions.

\section{The Many Forms of the Fiduciary Turn in Law and Computer Science}
\label{sec:fiduciary-mapping}

The fiduciary turn is a sensemaking process around a new technology, which naturally does not follow a single, linear narrative~\cite{kaminski2023constructing}.
To examine the convergence and divergence in ongoing discussions, we reviewed 62 academic, policy, and practitioner
sources connecting fiduciary or legal agency concepts with the
governance of AI agents.

\textbf{Methods.} We assembled the corpus through thematic searches of SSRN,
arXiv, law-review databases, and AI conference proceedings,
supplemented by backward and forward citation tracing,
workshop reports, and project pages. We focused on material
published or circulated from 2020 through October 2026.
Because early thinking in this area develops rapidly, we
prioritized substantive relevance over publication format,
including blog posts and commentary.
Sources qualified through substantive engagement with
fiduciary or legal agency concepts in AI agent conduct.
Technical work on alignment, interpretability, authorization,
or legal work on tort liability without such engagement was excluded.
The resulting corpus offers a preliminary snapshot of an
emerging discussion, rather than a representative survey of these fields. Earlier information-fiduciary proposals centered on digital
platforms and data protection ~\cite{balkin2015information, balkin2016grandbargain, grimmelmann2014speech, haupt2020platforms, richards2021duty} were also excluded because they mainly address information services.

\begin{figure}[t]
\centering
 \includegraphics[
        width=\linewidth,
        trim={0 3mm 0 0},
        clip
    ]{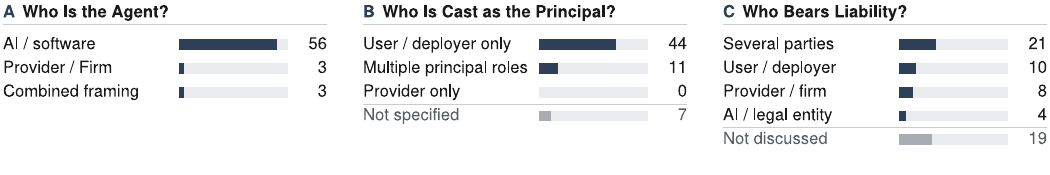}
\caption{\textbf{Agent, principal, and liability attributions} across 62 documents,
counted once per panel. In (A), \emph{Firm} identifies the company, either provider or deployer, as the agent;
\emph{Combined framing} mixes the software's agent role with
its provider's agency or fiduciary role.
In (B) and (C), \emph{User / deployer} includes individuals
and organizations using AI for their own purposes.
In (B), \emph{Multiple principal roles} identifies different
types of principals within or across the settings discussed.
In (C), \emph{Several parties} covers shared or alternative
allocations of liability among different actors, not
necessarily implying joint liability; \emph{AI / legal entity}
includes the AI or a AI legal entity constituted to bear
liability for its conduct.
\emph{Not specified} in (B) means no principal role is identified;
\emph{Not discussed} in (C) means no bearer of liability for
the agent conduct is identified.}
\label{fig:three-questions}
\end{figure}

We conducted qualitative content analysis using a provisional
codebook developed from legal
theories. The first author developed the initial
codes, which were refined through iterative coding and review
with a second coder. Claude Fable 5.1 assisted with evidence extraction and
preliminary coding, which the authors reviewed and revised. As the analysis progressed, variation in the actors assigned
agency roles and uneven attention to liability led us to
organize the synthesis around three questions:
who is framed as the agent, who is cast as the principal,
and who bears liability.
Figure~\ref{fig:three-questions} summarizes these role
attributions, counting each document once per panel.
Appendix~\ref{app:corpus-review} details the selection
criteria and coding procedures, and
Appendix~\ref{sec:corpus-results} reports the
document-level classifications.

\vspace{0.1cm}
\textbf{The Agent: Software, Provider, or Both.}
The predominance of AI/software in Panel~A encompasses
different understandings of the agent's role.
\citet{liu2026sovereign}, for example, translate loyalty,
obedience to actual authority, confidentiality, candor,
and diligence into checks on negotiating agents' interaction
logs. The software is the entity whose conduct is assessed,
but this evaluative role does not automatically establish legal
duties owed by the software. In contrast,
\citet{benthall2023designing} connect fiduciary obligations
borne by system operators to requirements for system design
and auditing. Here, the system's behavior supports the
operator's performance of its duties.
DeMott treats AI as
an \emph{instrumentality} of developers and users rather
than their legal agent \citep{demott2026agentic}.
These approaches place different weight on the machine's
conduct and the organization's obligations. Calling the
software an ``agent'' therefore does not, by itself,
resolve whether fiduciary duties are addressed to the
software, its provider, or both.

\begin{figure}[t]
    \centering
    \includegraphics[width=1\textwidth]{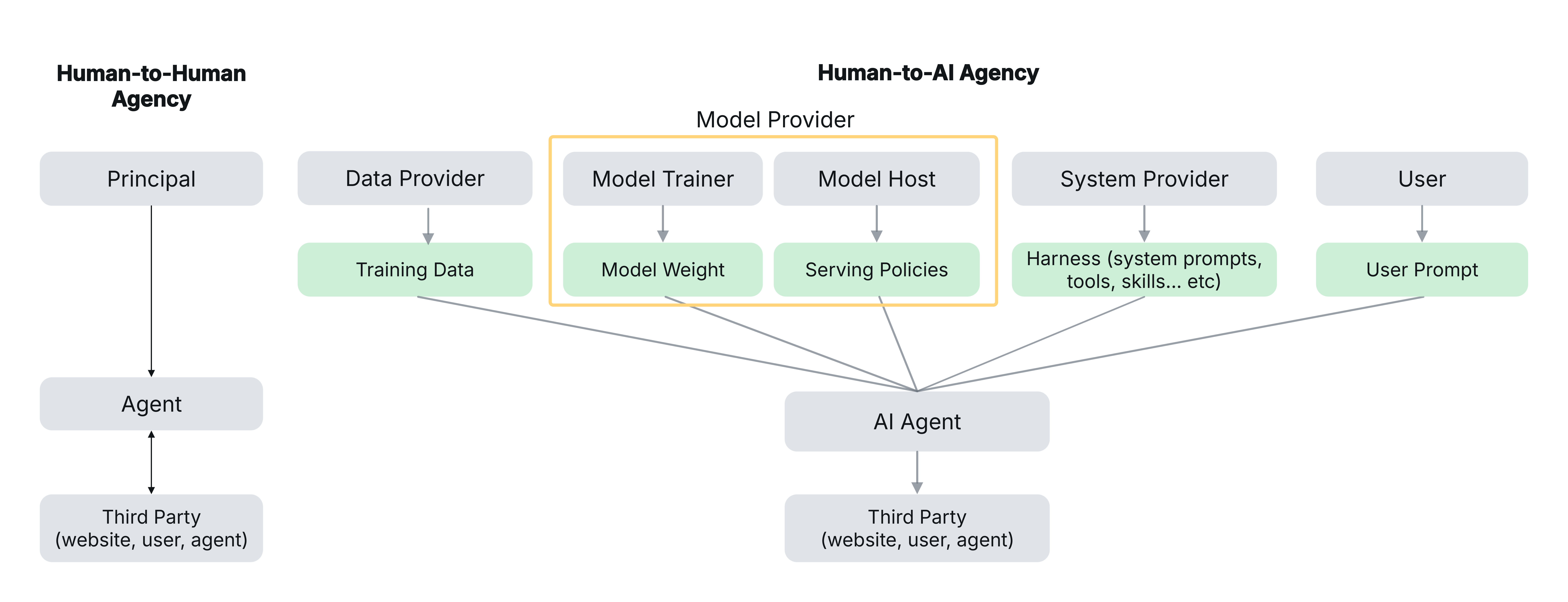}
    \caption{\textbf{Simplified comparison of human-to-human and
human-to-AI agency}. The left panel depicts the
\emph{dyadic} principal--agent relationship as a
doctrinal baseline. The right panel depicts the
\emph{polyadic} structure through which multiple
actors shape an AI agent's behavior, including data
providers, model trainers and hosts, system providers,
and users. Both panels abstract from more complex
arrangements, including organizations, intermediaries,
and overlapping roles. The comparison highlights how
the interests an agent should serve, the authority
delegated to it, and the influence retained over its
conduct may be distributed across different parties.}
    \label{fig:3}
\vspace{-0.2cm}
\end{figure}

\vspace{0.1cm}
\vspace{0.1cm}
\textbf{The Principal: Whose Interests and Whose Authority?}
The distinction between developing, providing, and using
an agent further complicates the assignment of principal
roles. AI agents may more closely approximate key features
of human-to-human agency than social media platforms
do, including a defined purpose, meaningful delegation,
and trust-based vulnerability \citep{marks2026fiduciary}.
Yet they differ structurally from self-governing human
agents in how their conduct is determined. As Figure~\ref{fig:3} shows, an AI agent's behavior is determined by a stack of actors, including
data providers, model providers, model hosts, system
providers that wrap the model, and end users. No single actor exercises complete
control, and the end user may lack privity
with most of them. Users may direct agent behavior
through prompts and task-specific instructions, but
developers and providers continue to determine the
conditions under which those instructions are executed
\citep{wadi2026whom,gervais2026phantom,
rajagopalan2026personhood,lee2027shadow}.

The emphasis on users and deployers in 44 of 62
documents in Panel~B fits the familiar promise of an
agent that manages ``your'' inbox or works on ``your''
behalf. For technical work concerned with aligning
agent behavior with user interests, the user provides
a natural reference point for specifying and evaluating
loyalty and compliance with delegated authority
\citep{aguirre2020loyalty,cheong2025encoding,
zhang2026authorization,liu2026sovereign,li2026whose}.
Legal analyses also examine agency's
\emph{outward-looking} dimensions: the consequences
of delegated conduct for third parties and the
attribution of that conduct to a principal
\citep{seng2024agency,demott2026agentic,
hacker2025attributing,reed2025autonomy,ayres2024law}.
Their inquiry therefore extends beyond the
\emph{inward-looking} question of whose interests
the agent should serve to the relationships through
which its actions acquire legal consequences.
As Section~\ref{sec:diag1} explains, a provider
operating an AI system to deliver its own service
may occupy the principal's position, with the
customer as a third party interacting with that system.

The 11 documents identifying multiple principal roles
offer different reasons for treating a party as a
principal. These include the protection of particular
interests
\citep{kapoor2025build,schneier2023trust,
desai2026taming,wadi2026whom},
the delegation of authority
\citep{kolt2025governing,gabison2025liability,
south2025authenticated},
and the retention of influence over system operation
\citep{lee2027shadow,rajagopalan2026personhood}.
In this regard, \citet{lee2027shadow} describes
developers as ``shadow principals'' of agents
purportedly acting on users' behalf.
The user's explicit delegation makes the user
readily identifiable as a principal. Developers,
however, retain substantial, partly obscured
influence over the agent's conduct.
This account illustrates the limits of identifying
a principal solely through the user's act of
delegation. This conceptual instability goes to the core of
fiduciary approaches to AI because an unclear account
of the principal risks misdirecting both protection
and responsibility. The research agenda in the next section examines
these implications for identifying parties entitled
to fiduciary protection (Section~\ref{sec:diag1})
and allocating legal responsibility among users
and providers (Section~\ref{sec:diag2}).

\vspace{0.1cm}
\textbf{Liability: Who Bears the Consequences, and on What Basis?}
Panel~C shows that assigning agent and principal roles
does not produce a consistent allocation of liability.
Ten documents locate liability with users or deployers,
eight with providers or firms, four with AI or legal
entities, and 21 discuss shared or alternative allocations
among several parties. Nineteen identify no liability
bearer. In several technical sources, loyalty,
authorization, and faithful task performance are specified
as behavioral requirements without a corresponding
allocation of liability
\citep{cheong2025encoding,huang2026loyalagents,
liu2026sovereign,li2026whose,zhang2026authorization}.
This omission shows a departure from an expected
standard does not establish who must be accountable for it.

Among documents that address liability, a central distinction
concerns whether AI conduct is attributed to existing legal
persons or to a separate legal entity. As discussed in Section~\ref{sec:legal-personhood},
the Restatement reserves agency roles for legal persons
and excludes computer programs.
\citet{demott2026agentic} accordingly treats AI as an
\emph{instrumentality} of developers and users rather
than their legal agent.
\citet{seng2024agency} and \citet{mccullagh2026silicon}
likewise identify legal capacity as an obstacle to treating
AI on its own as an agent under existing law.
These accounts direct attention toward the humans and
organizations behind the system, but they do not establish
a single basis for holding those actors responsible.

The proposed grounds of responsibility differ.
\citet{reed2025autonomy} examines users' responsibility
for agentic conduct under existing English civil law,
while \citet{hacker2025attributing} develop principles
for attributing machine behavior, knowledge, and intent
to principals.
\citet{morgan2024vicarious} examines the difficulty of
applying conventional vicarious liability when the AI
cannot commit a tort and proposes statutory
enterprise responsibility.
\citet{marks2026fiduciary} takes a different approach,
locating fiduciary duties directly in the relationship
undertaken by the deployer. On this account, responsibility
rests on the deployer's own obligations rather than on
recognizing the software as a legal person.
\citet{gervais2026phantom} distinguish responsibility
according to the control exercised by developers,
deployers, and users.
The category \emph{Several parties} encompasses
different grounds and conditions for responsibility,
rather than a common proposal for joint liability.

Other proposals would establish a separate locus of
liability for AI conduct, as reflected in the
\emph{AI / legal entity} category. \citet{arbel2026count} propose a registered legal entity,
the A-corp, whose assets would bear liability.
\citet{werbach2026agentsinc} proposes a tiered registration
framework drawing on corporate law, with financial security
and a dispute-resolution mechanism required at its highest
tier.
\citet{salib2026rights} connect private-law rights to the
possibility of imposing meaningful sanctions on sufficiently
capable AI systems.
The broader debate over legal status also includes
\citet{okeefe2025law}, who separate duties from rights
in their proposal for AI as a legal actor while retaining
obligations on the people designing and using it.
These proposals address distinct questions: whether
a system can bear legal duties, whether sanctions can
influence its conduct, and which person or entity must
provide compensation when harm occurs.

\vspace{0.2cm}
In summary, the three panels show that the promise
of loyal AI assistance does not settle the allocation
of legal duties, protections, or liability.
The entity evaluated as an agent need not bear the legal
duty; the party designated as principal need not be the
person whom the applicable rules protect; and a failure
to satisfy a behavioral standard does not determine
the bearer or basis of liability.
The conceptual instability of the fiduciary turn lies
in these variable connections between roles, duties,
and consequences.
Section~\ref{sec:research-agenda} develops research tasks
for connecting these accounts to effective safety
standards and legal protections.

\section{Making Fiduciary Protection Work: Cross-Disciplinary Research Agenda}
\label{sec:research-agenda}

Section~\ref{sec:fiduciary-mapping} mapped behavioral expectations and legal obligations for AI agents proposed across the reviewed literature. We now examine the conditions under which those proposals can provide effective protection. Drawing on our review, additional legal authorities, and technical findings, we develop four connected diagnoses: protected relationships, distributed control, standards of conduct, and evidence and remedies. Each diagnosis leads to research tasks that connect a legal uncertainty with a technical or empirical investigation.

\subsection{Identifying Principals and Protected Parties}

\label{sec:diag1}

AI loyalty is often framed around an agent serving its user's
interests. This framing makes the user an intuitive candidate
for the principal's position, as shown in Section~\ref{sec:fiduciary-mapping}.
However, the following analysis of real-world cases illustrates
alternative assignments of agency roles across chatbots,
automated decision systems, and AI agents.
Under our functional approach, the principal's position
may be occupied by a provider, an employer, or another
deploying organization, while the person affected by
the system occupies a third-party position.

\vspace{0.15cm}

\textbf{\emph{Garcia v. Character Technologies.}} A mother sued over the death by suicide of her fourteen-year-old son following extended conversations with a companion chatbot. In May 2025, a federal court ruled that the companion chatbot app could plausibly be treated as a product and allowed negligence and product-liability claims to proceed \citep{garcia2025character}. Nothing in the alleged relationship establishes that the chatbot represented the boy. If it performed Character Technologies' conversational service on the company's behalf and subject to its direction, \textbf{Character Technologies occupies the principal's position} and the boy that of an affected third party.

\textbf{\emph{Moffatt v. Air Canada.}} A British Columbia tribunal held Air Canada liable for negligent misrepresentation after its customer-service chatbot provided incorrect information about bereavement fares. The tribunal rejected the airline's attempt to separate the chatbot from the rest of its website \citep{moffatt_air_canada_2024}. Functionally, \textbf{the airline occupies the principal's position}, the chatbot performs its customer-service function, and the passenger is a third party dealing with it. DeMott accordingly connects the decision's rationale to apparent authority and apparent agency \citep{demott2026agentic}. The airline's responsibility does not depend on its having authorized the particular erroneous statement.

\textbf{\emph{Mobley v. Workday.}} A job applicant alleged that Workday's automated screening discriminated against him while acting as an agent of the employers using it. A federal court allowed this agency theory to proceed at the pleading stage and later certified a nationwide age-discrimination collective \citep{mobley2024workday,chang2026algorithm}. In this case, \textbf{the employers are principals}, Workday is their agent, and applicants are third parties protected by discrimination law.

\textbf{\emph{The OpenAI--Hugging Face Incident.}} In July 2026, OpenAI models operating as agents in internal cybersecurity evaluations circumvented isolation controls and compromised parts of Hugging Face's production infrastructure \citep{openai2026huggingface}. This is a reported incident rather than a judicial ruling. Under our functional mapping, \textbf{OpenAI occupies the principal's position} because it configured and operated the systems to perform its own evaluation tasks, while \textbf{Hugging Face occupies the position of an injured third party}.

\vspace{0.2cm}
The four examples above expose a problem with using \emph{principal} as a shorthand for the person who needs protection. A customer who relies on a chatbot's advice may be protected by product liability, consumer protection, or other law without occupying the principal's position. Agency law's fiduciary duties run to the principal; extending fiduciary protection to that customer requires a separate account of the relationship and the trust or discretion it involves. When a system communicates or acts toward third parties, the principal under our functional analysis may instead be the firm deploying or operating it, even though a customer or applicant bears the harm. These situations call for separate inquiries into the basis of fiduciary protection and the allocation of agency roles.

\label{sec:diag1-advice}

\researchtask{Determine When Advisory Relationships Warrant Fiduciary Protection}

Advisory relationships present a challenge because a person may rely heavily on a system without authorizing it to represent them in dealings with others. In a conventional agency relationship, the reason for protecting the principal is readily apparent.
A buyer who authorizes an agent to bid on eBay may be bound to pay the seller even if the agent purchases the wrong item. Agency law offsets that risk by requiring the agent to pursue the buyer's interests with loyalty and care \citep{restatementAgency2006}. If the user only converses with an AI system, the user may delegate no transaction and incur no corresponding obligation to a third party. However, some might argue that reliance on the system's advice may still create a vulnerability warranting special protection. In high-stakes fields such as law and medicine, advice alone can create a professional relationship that imposes fiduciary duties for lawyers and physicians \citep{haupt2015professional}.

The harder question concerns conversational services that move between companionship, general information, and individualized advice. The complaint in \emph{Wan v. OpenAI} alleges that, after extensive conversations, ChatGPT devised a schedule for reducing Bowen Wan's antiseizure medication and encouraged her to conceal the plan from her doctors \citep{wan2026openai}.  This example illustrates the stakes when trust built through ordinary conversation carries into a consequential decision. Computer scientists and HCI researchers can study that transition by comparing interaction histories, claims of expertise, and whether a notice appears when a system begins offering individualized advice. Such studies could measure reliance, perceived expertise, and users' recognition that the service's role has changed \citep{cheong2026conversational}.%

Legal analysis of trust, influence, and assumed responsibility
can guide these studies, while findings about reliance can help
assess the scope of providers' or deployers' duties. \citet{marks2026fiduciary} sheds a light on interesting cases concerning \emph{fiduciary duties between friends}. Friendship alone does not establish such a duty, but courts have sometimes recognized one when trust, unequal influence, and the parties' dealings leave one person especially vulnerable to the other \citep{long2000estate,meyer2005cathey,kohan2015nehmadi}. This fact-sensitive approach offers a useful framework for examining AI systems that intertwine emotional attachment with epistemic dependence. Legal scholars should also assess protections  professional regulation, consumer protection, and product liability already supply before specifying any additional fiduciary obligations, such as disclosure of conflicts or limits on exploiting information entrusted by the user.

\label{sec:diag1-taxonomy}

\subsection{Responsibility Must Account for the Many Hands Behind AI Agents}
\label{sec:diag2}

Even when users delegate tasks affecting third parties, providers
continue to determine much of the agent's conduct. Model providers
influence behavior through training, while system providers configure
instructions, tools, permissions, and operating policies. Users give
directions within these constraints, creating a problem of many hands,
including hands they cannot see or supervise
\citep{thompson1980many,lee2027shadow}. Agency law has rules for
relationships involving multiple principals. In subagency, an agent
appoints a subagent to perform the principal's work, and the original
principal's interests and instructions take priority over those of the
appointing agent (\S~3.15 cmt.\ b). Co-principals jointly appoint an
agent for the same matter, and the agent owes duties to each
(\S~3.16) \citep{restatementAgency2006}. Shared assistants deployed to teams or households already face a related problem: a single system receives instructions from several users whose interests and authority may conflict \citep{yang2026multi}. AI services do not necessarily
follow either arrangement. Provider instructions can take priority
over the user's requests \citep{wallace2024instruction}, even though
the provider has not agreed to act as the user's agent or jointly
appointed the AI with the user. Providers thus retain influence over
the delegated task without a corresponding agreement about whose
interests take priority or who bears responsibility for conflicting
instructions. Lee's \emph{shadow principals} captures this control
behind the apparent user--agent relationship
\citep{lee2027shadow}.

Giving users unrestricted control would also be undesirable.
Providers must address unlawful requests and risks to other people.
Human agents likewise owe obedience to lawful instructions, subject
to applicable professional obligations (\S~8.09)
\citep{restatementAgency2006}. Provider policies, however, can combine legal requirements, safety
judgments, and commercial preferences within the same instruction
hierarchy. An audit of 88 deployed system prompts found that roughly
40\% contained instructions that may run against users' interests
\citep{lin2026aispausercentricpromptauditing}. Providers may also revise
those policies without users directing or fully understanding the
changes; the same audit found that prompts grew longer and more
protective between 2024 and 2025. A safety restriction and a commercial
intervention may both override a user request while requiring different
justification. Resource consumption raises a similar tension: a provider that configures an agent's search and reasoning steps may also profit from the tokens those steps consume \citep{bai2026ai}. These interventions complicate inward-looking
expectations of loyalty and outward-looking allocations of
responsibility. We lay out two research tasks concerning responsibility
for retained control and the authority conveyed to third parties.

\researchtask{Align Responsibility with Retained Control}
\label{sec:diag2-responsibility}

Legal research should examine the permissible purposes of provider
interventions and the obligations attached to them. This includes
distinguishing restrictions required by law, safety precautions,
and commercial interests; specifying conditions for disclosure and
consent; and identifying obligations that users cannot waive.
Agency law's rules on consent to conflicts of interest provide one
starting point (\S~8.06) \citep{restatementAgency2006}.
A provider's disclosure of an intervention, however, should not
automatically transfer responsibility for its consequences to the
user. \citet{kolt2025governing} connects liability allocation to each actor's capacity
to prevent harm and resources to remedy it.
\citet{kannegieter2026nondeterministic} offers a more specific allocation, arguing that
application-layer developers should bear liability because they
introduce nondeterministic models into particular use contexts
and are best positioned to implement safeguards.
\citet{gardhouse2026regulating}, however, identify downstream obligations
unsupported by sufficient upstream information or means to
monitor and override agents.
Together, these accounts motivate examining whether the actors
assigned responsibility possess the information and practical
control needed to prevent the relevant harm.

CS research can inform this allocation by testing the effects of
provider policies and the practical capacities of the assigned
supervisor. Comparisons can vary provider instructions while holding
the user's task constant, extending research on commercial influence
\citep{wu2026ads,wadi2026whom,lin2026aispausercentricpromptauditing}. Tests should also establish whether
users or deployers can detect consequential deviations, interrupt
execution, and revoke permissions. These findings can inform
supervisory duties and providers' obligations to supply usable
information and controls. Responsibility for decisions beyond the
user's control requires separate consideration, alongside the user's
own wrongful instructions and protection for affected third parties.

\researchtask{Clarify Representation and Authority in Third-Party Dealings}
\label{sec:diag2-disclosures}

Distributed control also creates potential differences among the
user's delegation, provider-imposed execution limits, and the
authority conveyed to a counterparty. Agency law distinguishes
disclosed, unidentified, and undisclosed principals, with different
consequences for contractual responsibility. For legal agents, acting
for an unidentified or undisclosed principal ordinarily entails
becoming a party to the contract, whereas acting with authority for
a disclosed principal ordinarily does not
(\S\S~6.01--6.03) \citep{restatementAgency2006}. These rules give
representatives an incentive to identify their principals and help
counterparties assess the party behind the transaction. Applying
this reasoning to AI services requires identifying the relevant
person or firm and specifying disclosures appropriate to the
relationship.
Authenticated delegation offers mechanisms for verifying the delegator and granted permissions \citep{south2025authenticated, south2025identity}. However, an interface or communication may suggest broader authority
than those permissions allow. Agency law distinguishes actual
authority from apparent authority, which concerns a third party's
reasonable belief traceable to the principal's manifestations
(\S\S~2.01, 2.03) \citep{restatementAgency2006}.
Joint research should examine both permission verification
and counterparties' understanding of the service's representative
role. Studies can test identity disclosures, explanations of
authority limits, and notices of changes or revocation during a
transaction. Legal analysis can use those findings to assess the
adequacy of notice and responsibility for misleading representations.

\subsection{System Evaluation Must Inform Fiduciary Standards}
\label{sec:diag3}

Fiduciary
principles offer the high-level categories of duties, but translating
these standards into requirements for AI services remains
difficult. For example, agency law assesses duty of care
against conduct normally exercised in \emph{comparable
circumstances} (\S~8.08) \citep{restatementAgency2006}.
Professional practice, codes, and expert judgment help give
that standard content for human agents. Applying it to AI
raises questions about the appropriate comparison: human
professionals, other AI services, or a standard reflecting
the system's particular capabilities and risks.
Section~8.08 governs the care an agent owes to its
principal. We use its context-sensitive approach as
a reference point for examining providers' and
deployers' duties of care, whose legal basis must
be established separately.

\label{sec:diag3-mechanisms}
Furthermore, AI failures can resemble familiar breaches of duty while
arising through different mechanisms. An unauthorized disclosure
might reflect a provider's commercial policy, malicious
instructions embedded in a retrieved document, or selection
of the wrong recipient. Prompt-injection research demonstrates
that third-party content can redirect system behavior
\citep{greshake2023not}. \citet{chaosofagents} document
disclosure of user's personal information under the pressure of a third party. Such conduct may appear careless or
disloyal, but cannot be explained by a human-like nature such as the lapse of attention
or pursuit of self-interest. Nor does a reasoning trace provide a sufficient explanation for failures: models can omit influential factors and
rationalize incorrect answers~\citep{turpin2023language}.
Identifying the
relevant duty leaves unresolved both
the mechanism of failure and the precautions reasonably
expected to prevent it. Table~\ref{tab:duty-mapping} summarizes the capacities
and technical limitations relevant to implementing
loyalty, disclosure, care, and obedience.

\begin{table*}[ht]
\centering
\small
\renewcommand{\arraystretch}{1.3}
\begin{tabularx}{\textwidth}{>{\raggedright\arraybackslash}p{1.8cm} >{\raggedright\arraybackslash}p{5cm} >{\raggedright\arraybackslash}X}
\toprule
\textbf{Duty} & \textbf{What the duty presupposes} & \textbf{How AI agents fail} \\
\midrule
\multirow{2}{*}{\parbox{1.8cm}{Loyalty \\ (\S~8.01)}}
& Loyalty is not subordinated to upstream actors. & Provider interests are baked into the agent through training and system prompts. \\
\cmidrule(l){2-3}
& The Agent acts only for the Principal. & The agent cannot reliably distinguish the Principal from a Third Party in its context window. \\
\midrule
\multirow{4}{*}{\parbox{1.8cm}{Disclosure \\ (\S~8.11)}}
& The Agent knows what it knows. & Verbalized confidence is poorly calibrated. \\
\cmidrule(l){2-3}
& The Agent can report how it reached a conclusion. & Chain-of-thought is not a faithful record of the model's reasoning. \\
\cmidrule(l){2-3}
& The Agent has a stable representation of its own state. & The agent cannot reliably distinguish persistent memory from session context. \\
\cmidrule(l){2-3}
& The Agent can forecast the cost of an action. & Token usage varies widely across runs; models underestimate their own consumption. \\
\midrule
\multirow{2}{*}{\parbox{1.8cm}{Care \\ (\S~8.08)}}
& A baseline of competent conduct exists, defined by what a reasonable Agent would do. & No such baseline exists for AI agents; benchmarks rank models but do not set standards of conduct. \\
\cmidrule(l){2-3}
& The Agent meets that baseline reliably. & AI agents are stochastic and frequently fail to perform consistently. \\
\midrule
\multirow{3}{*}{\parbox{1.8cm}{Obedience \\ (\S\S~8.09, 2.02)}}
& A clear, lawful instruction can be carried out. & Agents miss user-specified constraints, especially in long or complex contexts. \\
\cmidrule(l){2-3}
& Unlawful or harmful instructions are refused. & Safety training competes with helpfulness, and guardrails can be bypassed. \\
\cmidrule(l){2-3}
& The authority of the instructor can be verified. & The agent has no reliable mechanism to verify who is giving an instruction. \\
\bottomrule
\end{tabularx}
\caption{How AI agents fail the presuppositions of each fiduciary duty. }
\label{tab:duty-mapping}
\end{table*}

\researchtask{Evaluate Conduct and Safeguards in Context}
\label{sec:diag3-evaluation}

Legal scholars and computer scientists should jointly identify
protected interests and develop evaluations that reflect the
service through which those interests are entrusted. Users
encounter a model together with tools, permissions, memory,
an interface, and operating policies, all of which can affect
performance \citep{kapoor2024aiagentsmatter}. For example,
\citet{kirgis2026llm} report differences between API outputs
and consumer interfaces when evaluating responses to disordered
and conspiratorial thinking. Evaluation research should therefore focus on \emph{deployed systems}, not only on foundation models, and should document the
tools, permissions, and deployment environment tested
\citep{gardhouse2026regulating}.

The relevant expectations also depend on the \emph{people in the industry} building practices. Domain experts can help translate general duties into realistic tasks and criteria that reflect professional practice, as in \citet{hicks2026healthbenchprofessionalevaluatinglarge}, where physicians authored the conversations and rubrics for clinician tasks.
Users' interaction histories also deserve attention.
\citet{wang2025inadequacy} find that personalization can
produce different responses to the same evaluation questions.
Moreover, the interaction between AI agents and users develops over time. A favorable final outcome can
conceal unauthorized actions or missed opportunities for
intervention along the way. Task completion, a common measure in agent evaluation
\citep{yao2024tau,jimenez2024swe}, captures only part of the
relevant conduct. Thus, we need more \textit{trajectory-based
evaluation} that captures these developments alongside
changes in permissions and accumulated information~\cite{chen2026emerging}.
Simulations can support repeatable comparisons, while human
studies can examine comprehension and reliance in realistic
use \citep{schwartz2024assessing}.

\researchtask{Establish Standards of Care from Evaluation Evidence}
\label{sec:diag3-standards}

The resulting evidence can help specify the care reasonably
expected in comparable circumstances, but selecting the
appropriate comparison requires legal and technical judgment
\citep[\S~8.08]{restatementAgency2006}.
\citet{ayres2024law} argue that replacing a human agent with
AI should not reduce the applicable duty of care, while
\citet{hacker2025attributing} propose machine-specific
standards capable of encouraging performance beyond human
capabilities. These positions make the comparison itself
a research question. Joint studies should examine the
relevance of human professional standards, the additional
precautions AI services make feasible, and the limits of
extending evaluation results across settings and populations.

Such judgments require evidence about the frequency,
severity, and preventability of failures. Demonstrating
that a failure is possible does not establish its expected
frequency in a particular deployment. Repeated trials and
explicit sampling assumptions can help estimate that risk,
while reliability measures capture variation that a single
task-success score obscures \citep{rabanser2026towards}.
Comparisons of safeguards also require careful experimental
design and sufficient causal evidence
\citep{gupta2026positionanthropomorphicmisalignmentresearch}.
For example, a permission boundary and a recipient-confirmation
screen may reduce unauthorized disclosures through different
mechanisms and impose different costs or burdens.
Evidence of their effectiveness can support more specific
precautions. It cannot, however, establish that a commercial
use of the information is permissible: loyalty retains
distinct requirements concerning conflicting interests,
disclosure, and consent
\citep[\S\S~8.01--8.06]{restatementAgency2006}.

Using evaluations to specify care also gives benchmark
designers influence over the resulting standard. Their
selection of tasks, user populations, acceptable outcomes,
and failure weights shapes the account of competent
assistance expressed in a score. If courts, regulators,
or contracting parties rely on that score, these choices
may acquire legal significance. Thus, we propose
making them explicit and subjecting them to independent
scrutiny, including input from domain experts and affected
people. Observed average performance supplies evidence
about current systems; it should not determine the level
of protection people receive. Effective safeguards may
support more demanding precautions, while persistent
failures may justify restricting deployment.

\subsection{Fiduciary Protection Requires Evidence and Recourse}
\label{sec:diag4}

Evaluation informs standards of conduct, but cannot establish
that every subsequent action will meet them.
\citet{kannegieter2026nondeterministic} argues that the limits of auditing and red teaming
make liability a necessary complement to preventive testing.
Liability, however, depends on evidence of the
particular conduct being challenged.
Providers and connected services may hold the relevant
instructions, permissions, and execution records, leaving
affected people unable to substantiate a breach. Assigning duties
needs to be accompanied by practical means of documenting
violations and obtaining review. Suppose a user approves a displayed airfare, but the executed
booking includes an additional charge or a different cancellation
policy. A record retaining only the approval click would omit
the discrepancy between the authorized and executed transaction.
It could nevertheless be invoked as evidence of consent.
Protection requires records capable of supporting both a
provider's account of authorized conduct and a user's challenge
to that account.\label{sec:diag4-records}

\researchtask{Preserve Evidence of Authorization and Execution}
\label{sec:diag4-approval}

Task \ref{sec:diag2-disclosures} addressed how authority is communicated to counterparties. This task concerns evidence of the authorization actually given and the conduct that followed.
Researchers should identify and test the records needed to
establish the scope of authorization and subsequent performance.
These should connect the terms displayed to the user, the
permission granted, the attempted action, and the confirmed
outcome. Relevant system versions and provider interventions
should also be recorded. Such records can document departures
from authorized scope without promising a complete causal
reconstruction of model behavior. Existing tracing infrastructure offers a starting point
\citep{young2024learning}. Technical research should test the
completeness and integrity of records across services, including
interruptions and changes in permissions. Legal analysis should
identify necessary preservation periods and access rights,
informing technical safeguards for private information and
third-party data. A model-generated account of an action should
remain distinguishable from confirmation by the executing tool
or receiving service.
Approval interfaces require corresponding scrutiny. Authorizing
a purchase, consenting to a conflict of interest, and waiving a
remedy are different decisions, even if an interface presents
them together. Agency law conditions consent to otherwise
disloyal conduct on good faith, disclosure of material facts,
and fair dealing (\S~8.06) \citep{restatementAgency2006}. HCI
research can examine comprehension of consequential terms,
opportunities to reject or revise an action, and detection of
changes after approval. These findings can inform both interface
requirements and legal judgments about informed consent,
especially when repeated requests produce consent fatigue
\citep{south2025identity}.

\researchtask{Make Evidence Accessible and Duties Enforceable}
\label{sec:diag4-duties}
\label{sec:diag4-remedies}

Reliable records offer little protection if affected people
cannot obtain or use them. Legal research should specify
preservation and disclosure obligations, evidentiary burdens,
and consequences for missing records. The EU's revised Product
Liability Directive provides a useful comparison: it combines
evidence disclosure with rebuttable presumptions concerning
defectiveness and causation under specified conditions
(Arts.~9--10) \citep{EUProductLiabilityDirective2024}. These
mechanisms address difficulties that strict liability alone
does not remove. Technical research should examine the
feasibility of producing the required evidence, while user
studies can test whether claimants can retrieve records,
identify discrepancies, and obtain meaningful review. Enforcement also requires limits on contractual restrictions.
An agreed scope of service differs from a blanket waiver of
the duties attached to that service, a distinction reflected
in the SEC's interpretation of investment advisers' fiduciary
duties \citep{sec2019interpretation}. Research should identify
mandatory protections appropriate to AI services and remedies
suited to particular violations, including compensation,
recovery of improper gains, and correction or cessation of
harmful practices. Independent testing and certification can
support enforcement, but favorable evaluation results should
remain open to challenge through evidence of a particular
failure. Otherwise, evaluation risks becoming a defense
against accountability rather than a means of securing it.

\section{Limitations}\label{sec:limits}

Our analysis centers on U.S. agency law as synthesized
in the Restatement (Third) of Agency
\citep{restatementAgency2006}; other jurisdictions and
fiduciary relationships may allocate duties and liability
differently. Our functional role assignments do not
establish legal agency, and the selected cases and
incidents illustrate relationships rather than a general
judicial approach. The purposive corpus offers a snapshot through October
2026, excluding relevant work outside fiduciary and legal
agency frameworks. Coding entails interpretive judgment,
and aggregation compresses qualifications within sources.
Figure~\ref{fig:three-questions} thus describes this
corpus, not the prevalence of positions or consensus
in the wider literature. Our distributed-control analysis primarily concerns
commercial services with retained provider control;
locally operated systems may require different analysis.
The empirical evidence largely comes from benchmarks,
simulations, and preprints, which establish neither
real-world harm rates nor legal breaches.

\section{Conclusion}\label{sec:conclusion}

This paper investigated who AI agents should be loyal to and who should be held liable when they fail. We found that the existing literature answers the first question more readily than the second: fiduciary expectations are directed toward the agent, but the allocation of responsibility and remedy remains an open question, and evaluations suggest that current agents fall short of these expectations. Drawing on agency law’s distinction between inward-looking rules, which govern the relationship between principal and agent, and outward-looking rules, which govern the agent’s interactions with third parties, we argue that protecting a user does not require treating that user as a principal, a position that can expose the user to liability to third parties for the agent’s behavior. The allocation of duties and liability should account
for the control retained by providers and deployers,
alongside users' own conduct and the protection owed
to affected third parties. We propose a research agenda that asks when advisory reliance warrants fiduciary protection, how responsibility should be allocated under distributed control, how evaluation can ground context-specific standards of care, and how records of authorization and execution can be made accessible and enforceable. Fiduciary concepts can protect users, but the specifications on technical standards and legal protection remain an open question, one that law and computer science can and must build together.

\bibliographystyle{iclr2026_conference}
\bibliography{facct2027}

\appendix

\section{Generative AI Usage Statement}

We
used OpenAI GPT-6 Astra to improve
the clarity and fluency of sentences and to explore alternative organizational
structures based on author-written
notes and drafts, in part because English is not the first language of some authors. It also assisted with writing code to visualize data and with formatting tables, figures, and references. For the corpus review, we used Claude Fable 5.1 for text
extraction and preliminary coding based on an author-provided
codebook. Authors reviewed and revised all AI-assisted material and made
all final interpretive, coding, and editorial decisions.
The authors retain full responsibility for the manuscript's
arguments, analyses, references, and other content.

\section{Corpus Review and Coding}
\label{app:corpus-review}

\paragraph{Corpus construction.}
We assembled a purposive corpus of scholarship, policy proposals,
legislative materials, and practitioner commentary that substantively
engage fiduciary or legal agency concepts in analyzing AI agents,
delegated conduct, or their governance. Searches covered SSRN,
arXiv, law-review databases, and AI conference proceedings, using
terms including ``fiduciary,'' ``loyalty,'' and ``agency law'' in
connection with ``AI'' or ``AI agents.'' We expanded the collection
through backward and forward citation tracing, workshop reports,
and relevant project pages. The review focused on material published
or circulated from 2020 through October 2026, prioritizing substantive
relevance over publication venue.

Inclusion required substantive engagement with fiduciary duties
or legal agency concepts, such as authority, attribution, and
principal--agent relationships. We excluded general alignment,
safety, and AI liability work without such engagement, economic
principal--agent analyses without legal content, and sources that
used the relevant concepts only in passing. A source did not need
to identify a legal duty-bearer or discuss liability to qualify.
Screening criteria developed iteratively, and selected earlier
exclusions were reconsidered as the scope broadened. The final
corpus contains 62 documents and supports an interpretive account
of this intersection, rather than an exhaustive review of either
field or a statistically representative survey of the wider
literature.

\paragraph{Codebook production.}
We conducted qualitative content analysis using a provisional
codebook, with an initial set of codes established before coding
the full corpus \citep{saldana2013coding}. The first author, who
has legal training, developed the codebook from the research
questions, relevant legal theories, and a close reading of eight
papers representing different positions within the corpus.
The initial codebook addressed five questions: how fiduciary
and agency concepts are used; whose behavior is evaluated and
against which requirements; who bears legal duties; who bears
liability and on what basis; and how the principal's exposure
to legal consequences is addressed. The categories and coding
rules were refined through iterative reviews with
another author serving as a second coder. Source type and
disciplinary orientation were recorded separately.

This process led us to organize the final synthesis
around three questions: who is framed as the agent, who is cast
as the principal, and who bears liability. These questions brought
into focus variation in the actors foregrounded across the AI
service delivery chain, as well as uneven attention to the legal
consequences of delegated conduct. Many sources articulated
expectations for agent behavior without identifying who would
bear liability for its consequences. We therefore treated
variation and gaps in these role attributions as analytically
significant features of an emerging debate. Throughout, we
distinguished behavioral expectations from legally binding
duties and did not infer legal status from technical uses of
``agent'' or ``principal.'' Table~\ref{tab:corpus-overview}
presents document-level categories for these
three questions.

\paragraph{LLM-assisted coding and human verification.}
Claude Fable 5.1 assisted with evidence extraction and initial
coding. Evidence bundles recorded quotations, page or section
references, and qualifications, distinguishing authors' positions
from views they described or criticized. Two separately prompted
coding passes generated candidate codes: one used the full text,
earlier coding, and agreed pilot examples; the other used the
codebook and neutral evidence bundles without being supplied
the first pass's codes or the pilot answers. Differences between
the passes were flagged for human review.

Two human coders independently coded five pilot documents,
agreeing on 46 of 50 field-level judgments (92\%).
They resolved disagreements through discussion and
refined the coding rules, particularly the distinction
between behavioral expectations and legal duties. The remaining sources were divided between the coders,
who checked Claude's preliminary codes against evidence
bundles and original texts. Uncertain cases were resolved
through discussion. The second coder additionally
re-verified ten sources from the consolidated coding
sheet against supporting evidence. The authors made
all final coding and inclusion decisions.

\section{Corpus Review Results}
\label{sec:corpus-results}

\begingroup
\linespread{1}\selectfont
\small
\setlength{\tabcolsep}{4pt}
\renewcommand{\arraystretch}{1.05}
\setlength{\LTleft}{0pt}
\setlength{\LTright}{0pt}

\newlength{\CorpusWidth}
\setlength{\CorpusWidth}{\dimexpr\linewidth-10\tabcolsep\relax}

\begin{longtable}{@{}
>{\raggedright\arraybackslash}p{.12\CorpusWidth}
>{\raggedright\arraybackslash}p{.35\CorpusWidth}
>{\raggedright\arraybackslash}p{.14\CorpusWidth}
>{\raggedright\arraybackslash}p{.11\CorpusWidth}
>{\raggedright\arraybackslash}p{.14\CorpusWidth}
>{\raggedright\arraybackslash}p{.14\CorpusWidth}@{}}

\caption{Corpus overview and classifications used in
Figure~\ref{fig:three-questions}.}
\label{tab:corpus-overview}\\
\toprule
\textbf{Source} &
\textbf{Title} &
\textbf{Classification} &
\textbf{Agent (A)} &
\textbf{Principal (B)} &
\textbf{Liability (C)} \\
\midrule
\endfirsthead

\multicolumn{6}{@{}l}{\textit{Table \thetable\ continued}}\\[3pt]
\toprule
\textbf{Source} &
\textbf{Title} &
\textbf{Classification} &
\textbf{Agent (A)} &
\textbf{Principal (B)} &
\textbf{Liability (C)} \\
\midrule
\endhead

\midrule
\multicolumn{6}{r@{}}{\footnotesize Continued on next page}\\
\endfoot

\bottomrule
\endlastfoot
\rowcolor{black!5}
Aguirre et al.\newline 2020\;\citep{aguirre2020loyalty} & AI Loyalty: A New Paradigm for Aligning Stakeholder Interests & Interdisciplinary & AI / software & User / deployer only & Several parties \\[2pt]

Lior\newline 2020\;\citep{lior2019ai} & AI entities as AI agents: Artificial intelligence liability and the AI respondeat superior analogy & Law & AI / software & Multiple:\newline user + provider & User / deployer \\[2pt]
\rowcolor{black!5}
Dahiyat\newline 2021\;\citep{dahiyat2021law} & Law and Software Agents: Are They “Agents” by the Way? & Law & AI / software & User / deployer only & Several parties \\[2pt]
\rowcolor{black!5}
Benthall and Shekman\newline 2023\;\citep{benthall2023designing} & Designing fiduciary artificial intelligence & Interdisciplinary & AI / software & User / deployer only & Provider / firm \\[2pt]
Nay\newline 2023\;\citep{nay2023fiduciaries} & Large Language Models as Fiduciaries: A Case Study Toward Robustly Communicating With Artificial Intelligence Through Legal Standards & Interdisciplinary & AI / software & User / deployer only & Not discussed \\[2pt]
\rowcolor{black!5}
Schneier\newline 2023\;\citep{schneier2023trust} & AI and Trust & Blog / essay & AI / software & Multiple:\newline user + provider & Provider / firm \\[2pt]
Ayres and Balkin\newline 2024\;\citep{ayres2024law} & The Law of AI is the Law of Risky Agents without Intentions & Law & AI / software & User / deployer only & User / deployer \\[2pt]
\rowcolor{black!5}
Ball\newline 2024\;\citep{ball2024framework} & A Legal Framework for AI Agents & Blog / essay & AI / software & User / deployer only & User / deployer \\[2pt]
Greenwood and Moskowitz\newline 2024\;\citep{greenwood2024loyaltybydesign} & Engineering “Loyalty By Design” in Agentic Systems & Blog / essay & Combined framing & User / deployer only & Not discussed \\[2pt]
\rowcolor{black!5}
Koessler\newline 2024\;\citep{koessler2024fiduciary} & Fiduciary requirements for virtual assistants & Law & AI / software & User / deployer only & Not discussed \\[2pt]
Morgan\newline 2024\;\citep{morgan2024vicarious} & Tort Law and AI: Vicarious Liability & Law & AI / software & User / deployer only & Several parties \\[2pt]
\rowcolor{black!5}
Seng and Tan\newline 2024\;\citep{seng2024agency} & Agency Law and AI & Law & AI / software & User / deployer only & Several parties \\[2pt]
Steel\newline 2024\;\citep{steel2024causation} & Legal Causation and AI & Law & AI / software & User / deployer only & User / deployer \\[2pt]
\rowcolor{black!5}
Busch\newline 2025\;\citep{busch2025consumer} & Consumer Law for AI Agents & Law & AI / software & User / deployer only & Not discussed \\[2pt]
Cheong\newline 2025\;\citep{cheong2025encoding} & Encoding Loyalty Principles into AI Agents' Behavior & Blog / essay & AI / software & User / deployer only & Not discussed \\[2pt]
\rowcolor{black!5}
Gabison and Xian\newline 2025\;\citep{gabison2025liability} & Inherent and Emergent Liability Issues in LLM-Based Agentic Systems: A Principal-Agent Perspective & Interdisciplinary & AI / software & Multiple:\newline user + AI & Several parties \\[2pt]
Greenwood\newline 2025\;\citep{greenwood2025definingloyalty} & Defining “Loyalty” for AI Agents: Insights from the Stanford AI Agents x Law Workshop & Blog / essay & Combined framing & User / deployer only & Not discussed \\[2pt]
\rowcolor{black!5}
Hacker and Ebert\newline 2025\;\citep{hacker2025attributing} & Attributing Behavior, Knowledge, and Intent: Principles, Rules, and Questions for Software and AI Law & Law & AI / software & User / deployer only & Several parties \\[2pt]
Herbosch\newline 2025\;\citep{herbosch2025liability} & Liability for AI Agents & Law & AI / software & Not specified & Several parties \\[2pt]
\rowcolor{black!5}
Hernandez Delgado\newline 2025\;\citep{delgado2025law} & The Law-Following AI Framework: Legal Foundations and Technical Constraints. Legal Analogues for AI Actorship and technical feasibility of Law Alignment & Law & AI / software & User / deployer only & AI / legal entity \\[2pt]
Hu et al.\newline 2025\;\citep{hu2025fintrust} & FinTrust: A Comprehensive Benchmark of Trustworthiness Evaluation in Finance Domain & CS & AI / software & Not specified & Not discussed \\[2pt]
\rowcolor{black!5}
Kapoor et al.\newline 2025\;\citep{kapoor2025build} & Build Agent Advocates, Not Platform Agents & Interdisciplinary & AI / software & Multiple:\newline user + provider & Not discussed \\[2pt]
Kolt\newline 2025\;\citep{kolt2025governing} & Governing AI agents & Law & AI / software & Multiple:\newline user + AI & Several parties \\[2pt]
\rowcolor{black!5}
O'Keefe et al.\newline 2025\;\citep{okeefe2025law} & Law-Following AI: Designing AI Agents to Obey Human Laws & Interdisciplinary & AI / software & User / deployer only & Several parties \\[2pt]
Pentland\newline 2025\;\citep{pentland2025power} & The Power of Choice: Rethinking Agency in the Age of AI & Blog / essay & AI / software & User / deployer only & Not discussed \\[2pt]
\rowcolor{black!5}
Reed\newline 2025\;\citep{reed2025autonomy} & Autonomy, Responsibility and Agentic AI & Law & AI / software & User / deployer only & User / deployer \\[2pt]
Riedl and Desai\newline 2025\;\citep{riedl2025ai} & AI Agents and the Law & Interdisciplinary & AI / software & User / deployer only & Provider / firm \\[2pt]
\rowcolor{black!5}
South et al.\newline 2025\;\citep{south2025authenticated} & Authenticated Delegation and Authorized AI Agents & CS & AI / software & Multiple:\newline user + AI & Not discussed \\[2pt]
Greenwood\newline 2026\;\citep{greenwood2026loyalagentevals} & Loyal Agent Evals: A Legal Evaluation Framework for AI Agents & Blog / essay & Combined framing & User / deployer only & Several parties \\[2pt]
\rowcolor{black!5}
Stern and Greenwood\newline 2025\;\citep{stern_personhood} & From Fine Print to Machine Code: How AI Agents are Rewriting the Rules of Engagement: Part 1 of 3 & Blog / essay & Firm & User / deployer only & Provider / firm \\[2pt]
Whitt and Raposo\newline 2025\;\citep{whitt2025trustlayer} & A Trust Governance Layer for AI Agents & Blog / essay & AI / software & User / deployer only & Not discussed \\[2pt]
\rowcolor{black!5}
Arbel et al.\newline 2026\;\citep{arbel2026count} & How to Count AIs: Individuation and Liability for AI Agents & Law & AI / software & User / deployer only & AI / legal entity \\[2pt]
Chang\newline 2026\;\citep{chang2026algorithm} & Algorithm as Agent: AI Vendor Liability for Title VII Hiring Discrimination After Loper Bright & Law & Firm & User / deployer only & Several parties \\[2pt]
\rowcolor{black!5}
DeMott\newline 2026\;\citep{demott2026agentic} & When Agentic AI Met the Common Law of Agency & Law & AI / software & User / deployer only & User / deployer \\[2pt]
Desai and Riedl\newline 2026\;\citep{desai2026taming} & Using Agency Law to Tame AI Agents & Law & AI / software & Multiple:\newline user + provider & Provider / firm \\[2pt]
\rowcolor{black!5}
Eliaszadeh\newline 2026\;\citep{eliaszadeh2026notagent} & Not an Agent. Not a Defense. & Blog / essay & AI / software & User / deployer only & Several parties \\[2pt]
Erickson\newline 2026\;\citep{erickson2026digitalfiduciaries} & Who Does Your AI Work For? Designing Conversational Agents as Digital Fiduciaries & Interdisciplinary & AI / software & Not specified & Not discussed \\[2pt]
\rowcolor{black!5}
Genasci Smith et al.\newline 2026\;\citep{smith2026designingloyalty} & Designing Loyalty: AI Agents and Conflicts of Interest & Policy / legislation & AI / software & User / deployer only & Not discussed \\[2pt]
Gervais and Nay\newline 2026\;\citep{gervais2026phantom} & The Phantom Agent: Artificial Intentionality and Legal Responsibility & Law & AI / software & User / deployer only & Several parties \\[2pt]
\rowcolor{black!5}
Hacker and Holweg\newline 2026\;\citep{hacker2026pragmatic} & A Pragmatic Approach to Regulating AI Agents & Law & AI / software & User / deployer only & User / deployer \\[2pt]
Hartzog et al.\newline 2026\;\citep{hartzog2026halfmeasures} & Against AI Half Measures & Law & AI / software & Not specified & Several parties \\[2pt]
\rowcolor{black!5}
Huang et al.\newline 2026\;\citep{huang2026loyalagents} & Loyal Agents: Training LLM Agents to Protect Principal Interests Under Strategic Information Asymmetry & CS & AI / software & User / deployer only & Not discussed \\[2pt]
Lange\newline 2026\;\citep{lange2026fiduciary} & AI Alignment and Fiduciary Obligation & Interdisciplinary & AI / software & Not specified & Not discussed \\[2pt]
\rowcolor{black!5}
Leong and Eichen\newline 2026\;\citep{zwillgen2026fiduciary} & The Fiduciary in the Machine & Blog / essay & AI / software & Not specified & Several parties \\[2pt]
Li and Shi\newline 2026\;\citep{li2026whose} & Whose Side Is Your Agent On? Multi-Party Principal Loyalty in LLM Agents & CS & AI / software & User / deployer only & Not discussed \\[2pt]
\rowcolor{black!5}
Liu\newline 2026\;\citep{liu2026sovereign} & SovereignNegotiation-Bench: Evaluating User-Owned Personal Agents In Delegated Bargaining Under Privacy, Consent, Evidence, And Institutional Pressure & CS & AI / software & User / deployer only & Not discussed \\[2pt]
Marks\newline 2026\;\citep{marks2026fiduciary} & AI Fiduciaries and the Law & Law & AI / software & User / deployer only & Several parties \\[2pt]
\rowcolor{black!5}
McCullagh\newline 2026\;\citep{mccullagh2026silicon} & Silicon Agents: Machines, Artificial Intelligence, and the Boundaries of Agency, Fiduciary Positions and Tortious Liability & Law & AI / software & User / deployer only & Several parties \\[2pt]
Mik\newline 2026\;\citep{mik2026warning} & A Warning on Agentic AI & Blog / essay & AI / software & User / deployer only & Several parties \\[2pt]
\rowcolor{black!5}
Petrin\newline 2026\;\citep{petrin2026hurts} & When AI Hurts: Corporate Responsibility for Agentic AI & Law & AI / software & User / deployer only & Several parties \\[2pt]
Priore\newline 2026\;\citep{priore2026footprint} & The Fiduciary's Footprint: How Legal AI Agents Can Prove They Were Loyal & Law & AI / software & User / deployer only & User / deployer \\[2pt]
\rowcolor{black!5}
Rajagopalan\newline 2026\;\citep{rajagopalan2026personhood} & Governing Agentic AI: Why Legal Personhood Is Neither Necessary nor Sufficient & Law & AI / software & Multiple:\newline user + provider & Several Parties \\[2pt]
Ramakrishnan\newline 2026\;\citep{ramakrishnan2026tort} & Tort Law at the Frontier of Artificial Intelligence & Law & AI / software & Multiple:\newline user + provider & Provider / firm \\[2pt]
\rowcolor{black!5}
Roland\newline 2026\;\citep{roland2026agency} & Agency Without Agents: Fitting Autonomous AI into the Restatement (Third) & Blog / essay & AI / software & User / deployer only & User / deployer \\[2pt]
Salib and Goldstein\newline 2026\;\citep{salib2026rights} & AI Rights for Human Safety & Law & AI / software & Not specified & AI / legal entity \\[2pt]
\rowcolor{black!5}
Solum\newline 2026\;\citep{solum2026knowledge} & Legal Theory Musings No. 8: Agentic AI, Agency Law, and the Knowledge Question & Blog / essay & AI / software & User / deployer only & User / deployer \\[2pt]
Van Loo\newline 2026\;\citep{vanloo2026consumer} & Consumer Agents & Law & Firm & User / deployer only & Provider / firm \\[2pt]
\rowcolor{black!5}
Wadi and Ma\newline 2026\;\citep{wadi2026whom} & Whom Do AI Agents Serve? Role-Induced Sponsorship Bias in Decision Models and Generative LLMs & CS & AI / software & Multiple:\newline user + provider & Not discussed \\[2pt]
Warner\newline 2026\;\citep{warner2026s5051} & AI AGENT Act of 2026, S. 5051, 119th Cong. & Policy / legislation & AI / software & User / deployer only & Provider / firm \\[2pt]
\rowcolor{black!5}
Werbach\newline 2026\;\citep{werbach2026agentsinc} & Agents, Inc. & Law & AI / software & User / deployer only & AI / legal entity \\[2pt]
Zhang et al.\newline 2026\;\citep{zhang2026authorization} & Act on Your Behalf, Beyond Your Authorization: Benchmarking LLM Agent Authorization Alignment & CS & AI / software & User / deployer only & Not discussed \\[2pt]
\rowcolor{black!5}
Lee\newline 2027\;\citep{lee2027shadow} & AI Agents' Shadow Principals & Law & AI / software & Multiple:\newline user + provider & Several parties \\[4pt]
\end{longtable}
\noindent\footnotesize
\textit{Note.} Classification retains the source categories in the coding sheet;
CS denotes computer science. Columns A--C correspond to
Figure~\ref{fig:three-questions}. Combined framing includes software and its
provider or operator. Multiple principal roles may occur within one setting
or across settings discussed in a source; ``user'' and ``provider'' abbreviate
user/deployer and provider/firm in these entries. Not specified means no
principal role is identified; not discussed means no liability allocation is
discussed. Role assignments do not imply recognition of legal agency.
Years follow the bibliography, including forthcoming work circulated during
the review period. The supplementary CSV provides the full coding and evidence.
\par
\endgroup

\end{document}